\documentclass[]{fairmeta}
\usepackage{amsmath,amssymb}
\usepackage{wrapfig}
\usepackage{url}
\usepackage{tikz}
\usetikzlibrary{positioning, fit, backgrounds, calc, arrows.meta}
\pgfdeclarelayer{deepbg}
\pgfsetlayers{deepbg,background,main}
\definecolor{inputblue}{HTML}{DBEAFE}
\definecolor{inputbluebrd}{HTML}{93C5FD}
\definecolor{encodergreen}{HTML}{D1FAE5}
\definecolor{encodergreenbrd}{HTML}{6EE7B7}
\definecolor{seqyellow}{HTML}{FEF3C7}
\definecolor{seqyellowbrd}{HTML}{FCD34D}
\definecolor{attnpurple}{HTML}{EDE9FE}
\definecolor{attnpurplebrd}{HTML}{A78BFA}
\definecolor{headorange}{HTML}{FFEDD5}
\definecolor{headorangebrd}{HTML}{FDBA74}
\definecolor{postgray}{HTML}{F3F4F6}
\definecolor{postgraybrd}{HTML}{9CA3AF}
\definecolor{outputpink}{HTML}{FCE7F3}
\definecolor{outputpinkbrd}{HTML}{F9A8D4}
\definecolor{fittrainable}{HTML}{F0FDF4}
\definecolor{fitnontrainable}{HTML}{FFF7ED}
\definecolor{annotext}{HTML}{6B7280}
\title{Generative Contextual Ranking: Request-Level Global Optimization of Recommendation Slates}
\author[1]{Lawrence Liu}
\author[1,*]{Wenjie Hu}
\author[1]{Renjie Jiang}
\author[1]{Bin Kuang}
\author[1]{Xuezhu Tian}
\author[1]{Li Yu}
\author[1]{Bin Ren}
\author[1]{Maggie Wu}
\author[1]{Songbin Liu}
\author[1]{Peng Wu}
\author[1]{Linna Du}
\author[1]{Tianqi Lu}
\author[1]{Ziliang Zhao}
\author[1]{Xuhang He}
\author[1]{Yuting Zhang}
\author[1]{Ji Liu}
\author[1]{Rui Li}
\author[1]{Qunshu Zhang}
\affiliation[1]{Meta AI, Menlo Park, USA}
\contribution[*]{Corresponding author}
\abstract{Modern recommender systems typically score user–item pairs independently, even though users consume recommendations as ordered slates. This mismatch prevents rankers from modeling how an item’s utility depends on earlier recommendations and can place redundant content close together, reducing diversity and degrading user experience. To solve this problem, we propose Generative Contextual Ranking (GCR), which replaces independent scoring with autoregressive, request-level slate construction. At each step, GCR selects an item conditioned on the user's history and the items already placed, capturing inter-item effects such as topical redundancy, complementarity and position dependence. GCR is a lightweight architectural change that can be inserted at any ranking stage without a full-stack rewrite. Its principal cost is the serving overhead of autoregressive decoding, which we offset with a set of serving optimizations that improve throughput by approximately 10$\times$. Experiments on a large-scale short-form video platform and on a public benchmark demonstrate GCR can improve offline prediction quality and deliver statistically significant online gains.}
\date{\today}
\correspondence{Wenjie Hu at \email{wenjiehu@meta.com}}
\begin{document}
\maketitle
\section{Introduction}
Modern recommendation systems are predominantly built on a pointwise user--item scoring paradigm~\citep{covington2016deep,zhai2024actions}. In the ranking stage, each candidate is evaluated in isolation. The model sees a single user–item pair, predicts multiple engagement events, such as like, share, etc, and reduces them to one score by which candidates are then ranked. This independence is precisely what has made the paradigm so successful. Because no candidate's score depends on any other, scoring is embarrassingly parallel, can be sharded and cached freely, and maps cleanly onto the multi-stage retrieval-and-ranking funnel that powers large-scale platforms.
That assumption, however, does not match how recommendations are delivered. To balance serving cost, latency, throughput, and user experience, production systems rarely return one item at a time. They return multiple items in a single request, commonly referred to as a slate~\citep{wang2019sequential}. Users consume the slate in order, so the value of an item depends on what preceded it. A user who enjoys cat videos, for instance, will engage far less with the fifth consecutive cat video than with the first, even though all five match that user's interests equally well. The items, however, are still selected independently. Each is scored as though it were the first item in the request, with no awareness of the others chosen alongside it.
This mismatch between pointwise scoring and slate-level consumption introduces two limitations. First, the model cannot exploit the full recommendation context, since the prediction for an item is made without knowledge of what has already been shown in the same request. Second, near-duplicate items receive near-identical scores and are therefore ranked adjacent to one another. Production systems patch this with a policy layer that runs downstream of ranking and applies diversity rules to push similar items apart. Such corrections are blunt. They reorder a list whose composition is already fixed, and they offer no guarantee that the resulting slate is a coherent sequence rather than a merely spread-out one.
Recent generative recommendation methods offer a promising alternative by casting recommendation as sequence generation. Systems such as OneRec generate an entire request end-to-end, conditioning each item on the full request context~\citep{onerec}. These approaches, however, typically decode over semantic IDs (SIDs)~\citep{rajput2023tiger}, intermediate tokens that must be carefully constructed and then mapped back to real items. Their effectiveness is therefore tightly coupled to the quality of the SID vocabulary, which adds substantial modeling complexity and leaves a gap between what the model emits and what the system can serve. Adopting such systems also requires redesigning the existing retrieval, ranking model and the serving stack, a cost few production platforms can absorb in a single step.
To address these challenges, we propose \textbf{Generative Contextual Ranking (GCR)}, which captures the slate-level, context-aware benefits of generative modeling while remaining compatible with existing recommendation infrastructure. Instead of scoring items independently, GCR constructs the output slate autoregressively. At each step, it selects the next item conditioned on both the user interaction history and the items already selected for the current request. GCR decodes directly over real candidate items rather than intermediate SIDs, so every step emits something the system can serve and no separate token vocabulary must be learned or maintained. GCR also executes the policy layer inside the decoding loop, so the slate satisfies diversity and product rules as it is built rather than through post-hoc correction alone.
Our approach offers four main advantages.
\begin{itemize}
 \item \textbf{Request-level contextual slate construction.} GCR updates each remaining candidate's engagement predictions using the evolving selected prefix and constructs the slate greedily. This gives the predictor within-request context that independent scoring omits.
 \item \textbf{Stage-agnostic deployment.} The same formulation can serve as early-stage ranking (ESR), late-stage ranking (LSR), or post-LSR reranking. GCR can be inserted at any one of these stages, or subsume several of them, allowing teams to adopt it where it delivers the most value.
 \item \textbf{Decoding over real items.} GCR decodes directly over real candidate item IDs rather than intermediate SIDs. It therefore inherits neither the modeling complexity of SID construction nor its dependence on SID quality, and every decoding step emits an item the system can serve. This lets GCR attach to an existing recommendation stack and supports step-by-step, low-risk adoption rather than a full-stack rewrite.
 \item \textbf{Capacity-neutral serving.} We show that autoregressive slate construction with an in-model policy layer is feasible at industrial scale. A set of serving optimizations recovers approximately 10$\times$ in throughput, allowing GCR to replace the production ranker on the same hardware.
\end{itemize}
{\sloppy
\section{Related Work}
\subsection{Sequential and Context-Aware Ranking}
  Sequential recommendation models use self-attention, target-aware attention,
  and memory mechanisms to encode users' interaction histories
  \citep{kang2018self,sun2019bert4rec,zhou2018deep,xia2023transact,zhai2024actions,pi2019practice}.
  These methods produce rich representations of user preferences but typically
  retain a pointwise prediction objective: each candidate is scored against the
  user context independently of the other items selected for the same slate.
  Context-aware reranking methods incorporate cross-item interactions using
  recurrent encoders, self-attention, or personalized set representations
  \citep{ai2018learning,pei2019personalized,pang2020setrank,li2022pear,xi2022mir}.
  Permutation-based approaches instead evaluate or select among candidate
  orderings~\citep{shi2023pier}. Most of these methods either refine all candidate
  scores in a single pass or choose among slates constructed in advance. GCR
  differs by constructing the deployed slate sequentially: at every step, each
  remaining candidate is evaluated in the context of the items actually selected
  at preceding positions.
  \subsection{Generative Slate Construction}
  Prior work has approached slate optimization through reinforcement learning,
  autoregressive generation, and non-autoregressive generative modeling.
  SlateQ~\citep{ie2019slateq} makes reinforcement learning tractable by
  decomposing slate utility into per-item value estimates under a user-choice
  model. Autoregressive methods such as Seq2Slate and GFN4Rec construct ordered
  slates through sequential selection
  \citep{bello2019seq2slate,liu2023generative}. More recent systems improve
  generation efficiency or preference alignment using multi-token prediction and
  hierarchical planning~\citep{lin2025gref,pang2025higr}.
  Alternative formulations include context-wise generative reranking, generator--
  evaluator frameworks, conditional variational models, and diffusion-based slate
  generation
  \citep{feng2021grn,ren2024nonautoregressive,jiang2019beyond,tomasi2025diffslate}.
  These approaches differ in whether they generate a single slate directly,
  produce several alternatives, or refine candidate scores jointly. GCR builds on autoregressive candidate selection by predicting multiple engagement outcomes conditioned on the selected prefix and applying configurable, non-learned policies at each decoding step. Our focus is integrating this contextual prediction and policy execution into a compiled GPU-resident ranking system.
  \subsection{GPU-Native Recommendation Serving}
  GPU-native serving systems move traditionally external recommendation
  operations into the model graph to reduce communication and synchronization
  overhead. SilverTorch~\citep{xue2026silvertorch}, for example, represents
  approximate nearest-neighbor retrieval and feature filtering as in-model tensor
  operations, replacing standalone CPU services at the retrieval stage.
  GCR applies this principle to autoregressive ranking. Unlike retrieval
  components that execute once per request, GCR's policy layer must be evaluated
  after every decoding step. Keeping this logic outside the model would introduce
  repeated CPU--GPU synchronization or service calls. GCR therefore expresses
  value aggregation and policy constraints as GPU-resident tensor operations and
  executes them within the same compiled graph as the decoder.
}
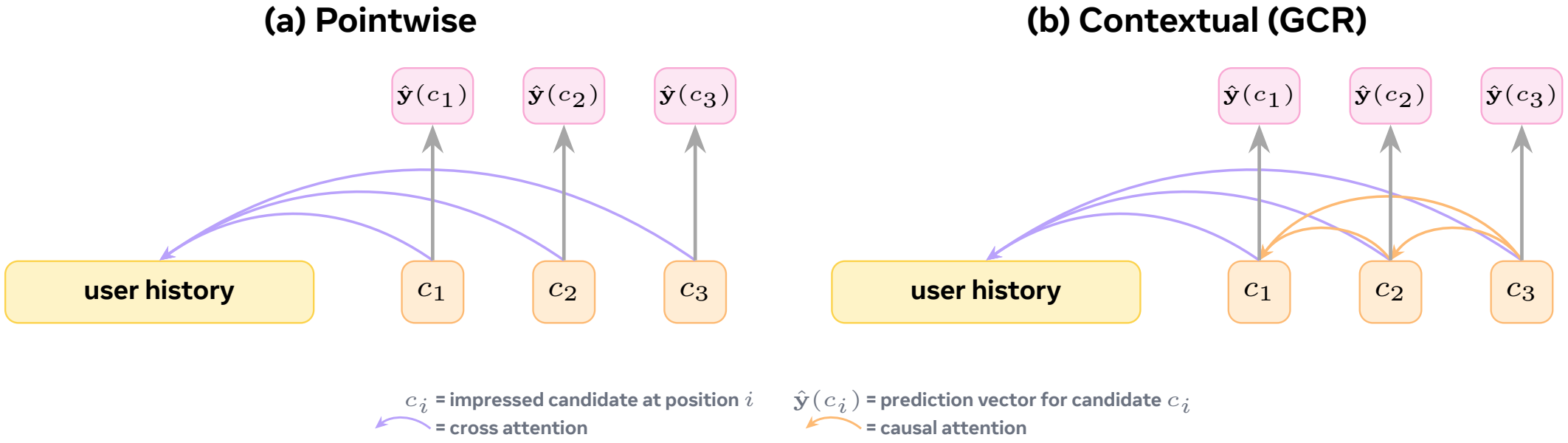
\begin{figure}[t]
\centering
\resizebox{0.85\textwidth}{!}{%
\begin{tikzpicture}[
    >=Stealth,
    font=\sffamily\footnotesize,
    seqbox/.style={
        draw=seqyellowbrd, fill=seqyellow, rounded corners=3pt,
        minimum height=0.5cm, minimum width=0.5cm, align=center,
        inner sep=1pt, font=\scriptsize},
    candbox/.style={
        draw=headorangebrd, fill=headorange, rounded corners=3pt,
        minimum height=0.5cm, minimum width=0.5cm, align=center,
        inner sep=1pt, font=\scriptsize},
    outbox/.style={
        draw=outputpinkbrd, fill=outputpink, rounded corners=3pt,
        minimum height=0.45cm, minimum width=0.6cm, align=center,
        inner sep=1pt, font=\sffamily\tiny},
    panellabel/.style={font=\sffamily\small\bfseries},
    anno/.style={font=\sffamily\tiny\itshape, text=annotext},
]
\begin{scope}[local bounding box=leftpanel]
\node[seqbox, minimum width=2.5cm, font=\sffamily\scriptsize] (Luih) at (0,0) {user history};
\node[candbox, right=0.7cm of Luih] (Lc1) {$c_1$};
\node[candbox, right=0.55cm of Lc1] (Lc2) {$c_2$};
\node[candbox, right=0.55cm of Lc2] (Lc3) {$c_3$};
\foreach \src in {Lc1, Lc2, Lc3}{
    \draw[-{Stealth[length=3.5pt,width=3pt]}, draw=attnpurplebrd!80, line width=0.6pt]
        (\src.north) to[bend right=35] (Luih.north);
}
\node[outbox, above=1.1cm of Lc1] (Ly1) {$\hat{\mathbf{y}}(c_1)$};
\node[outbox, above=1.1cm of Lc2] (Ly2) {$\hat{\mathbf{y}}(c_2)$};
\node[outbox, above=1.1cm of Lc3] (Ly3) {$\hat{\mathbf{y}}(c_3)$};
\foreach \c/\y in {Lc1/Ly1, Lc2/Ly2, Lc3/Ly3}{
    \draw[->, thick, color=gray!70] (\c.north) -- (\y.south);
}
\end{scope}
\node[panellabel, anchor=south] at ([yshift=4pt]leftpanel.north) {(a) Pointwise};
\begin{scope}[local bounding box=rightpanel, shift={(6.7cm,0)}]
\node[seqbox, minimum width=2.5cm, font=\sffamily\scriptsize] (Ruih) at (0,0) {user history};
\node[candbox, right=0.7cm of Ruih] (Rc1) {$c_1$};
\node[candbox, right=0.55cm of Rc1] (Rc2) {$c_2$};
\node[candbox, right=0.55cm of Rc2] (Rc3) {$c_3$};
\foreach \src in {Rc1, Rc2, Rc3}{
    \draw[-{Stealth[length=3.5pt,width=3pt]}, draw=attnpurplebrd!80, line width=0.6pt]
        (\src.north) to[bend right=35] (Ruih.north);
}
\foreach \src/\dst in {Rc2/Rc1, Rc3/Rc1, Rc3/Rc2}{
    \draw[-{Stealth[length=3.5pt,width=3pt]}, draw=headorangebrd, line width=0.6pt]
        (\src.north) to[bend right=55] (\dst.north);
}
\node[outbox, above=1.1cm of Rc1] (Ry1) {$\hat{\mathbf{y}}(c_1)$};
\node[outbox, above=1.1cm of Rc2] (Ry2) {$\hat{\mathbf{y}}(c_2)$};
\node[outbox, above=1.1cm of Rc3] (Ry3) {$\hat{\mathbf{y}}(c_3)$};
\foreach \c/\y in {Rc1/Ry1, Rc2/Ry2, Rc3/Ry3}{
    \draw[->, thick, color=gray!70] (\c.north) -- (\y.south);
}
\end{scope}
\node[panellabel, anchor=south] at ([yshift=4pt]rightpanel.north) {(b) Contextual (GCR)};
\node[anno, anchor=north, align=center]
    at ($(leftpanel.south)!0.5!(rightpanel.south)+(0,-0.4cm)$) {%
\begin{tabular}{@{}r@{\,=\,}l@{\qquad}r@{\,=\,}l@{}}
$c_i$ & impressed candidate at position $i$ & $\hat{\mathbf{y}}(c_i)$ & prediction vector for candidate $c_i$ \\
\tikz[baseline=-0.6ex]{\draw[-{Stealth[length=3pt,width=2.5pt]}, draw=attnpurplebrd!80, line width=0.5pt] (0.45,0) to[bend right=40] (0,0);} & cross attention &
\tikz[baseline=-0.6ex]{\draw[-{Stealth[length=3pt,width=2.5pt]}, draw=headorangebrd, line width=0.5pt] (0.45,0) to[bend right=40] (0,0);} & causal attention \\
\end{tabular}%
};
\end{tikzpicture}
}
\caption{Attention-pattern comparison during teacher-forced training over the ordered impressed sequence $\mathcal{I}$. \textbf{(a)~Pointwise:} each impressed candidate $c_i$ cross-attends only to the user history, so $\hat{\mathbf{y}}(c_i)$ is independent of the other impressed candidates. \textbf{(b)~Generative Contextual Ranking:} each impressed candidate $c_i$ additionally causally attends to the preceding impressed candidates $c_1, \ldots, c_{i-1}$, so $\hat{\mathbf{y}}(c_i)$ is conditioned on the logged prefix $\mathcal{I}_{<i}$.}
\label{fig:pointwise-vs-contextual}
\end{figure}
\section{Problem Formulation}
Generative Contextual Ranking (GCR) is agnostic to its position in a
  multi-stage recommendation pipeline: it can serve as an Early-Stage Ranker
  (ESR), Late-Stage Ranker (LSR), or post-LSR reranker. Accordingly, the input
  may contain tens to thousands of candidates, while the output slate may
  contain tens to hundreds of items.
Formally, let $\mathcal{H}=(h_1,\ldots,h_n)$ denote a user's interaction history,
  ordered chronologically, and let
  $\mathcal{C}=\{c_1,\ldots,c_K\}$ denote the candidate set of $K$ supplied by the
  upstream stage. GCR constructs an ordered slate
  $\mathcal{O}=(o_1,\ldots,o_S)$, where $S$ is the slate length and $S\leq K$. We define
$\mathcal{O}_{<s} = (o_1, \ldots, o_{s-1})$ as the slate prefix at
step $s$, and $\mathcal{C}_s = \mathcal{C} \setminus \mathcal{O}_{<s}$ as the
candidates still remaining at that step. The selection of $o_s$ depends on both
the UIH $\mathcal{H}$ and the prefix $\mathcal{O}_{<s}$.
  \subsection{Pointwise Ranking}
  A conventional ranker predicts user engagement with each candidate
  independently. Let $\mathcal{F}_u$ denote user-side features and
  $\mathcal{F}_{c_i}$ denote the features of candidate $c_i$. For $J$
  engagement tasks, the model produces
  \begin{equation}
  \label{eq:pointwise-prediction}
  \begin{aligned}
  \hat{\mathbf{y}}(c_i)
  &= [\hat{y}_1(c_i), \ldots, \hat{y}_J(c_i)] \\
  &= f_\theta(c_i \mid \mathcal{H}, \mathcal{F}_u, \mathcal{F}_{c_i}),
  \quad \forall\, c_i \in \mathcal{C}.
  \end{aligned}
  \end{equation}
  where
  $\hat{\mathbf{y}}(c_i)$
  contains predictions for outcomes such as likes, watch time, and shares.
  Because the prediction for $c_i$ does not depend on the other selected
  items, its estimated utility is unchanged by the composition or ordering of
  the slate. Consequently, inter-item effects must be handled by downstream
  reranking or rule-based adjustments.
  \subsection{Contextual Prediction}
  GCR instead updates each candidate's predictions as the slate is constructed.
  At step $s$, it computes
  \begin{equation}
  \label{eq:contextual-prediction}
  \hat{\mathbf{y}}_s(c_i)
  =
  f_{\theta}
  \left(
  c_i
  \mid
  \mathcal{H},
  \mathcal{F}_u,
  \mathcal{F}_{c_i},
  \mathcal{O}_{<s}
  \right),
  \qquad c_i\in\mathcal{C}_s.
  \end{equation}
  Thus, the predicted utility of a candidate may change as the slate prefix
  evolves. This conditioning enables GCR to model inter-item effects that are
  invisible to pointwise rankers. For example, the model can reduce the
  predicted engagement of a candidate when topically similar content already
  appears in $\mathcal{O}_{<s}$, or increase it when the candidate complements
  the preceding items. Figure~\ref{fig:pointwise-vs-contextual} illustrates
  this distinction.
  \subsection{Policy Layer}
  \label{subsec:policylayer}
At each decoding step the model produces an engagement-prediction vector
$\hat{\mathbf{y}}_s(c)$ for every remaining candidate, while selection requires a
single comparable score. The component that performs this reduction exists in
most industrial ranking systems, though its scope and name vary across
platforms. We refer to it as the \emph{policy layer}. In our design it has two
stages.
First, a value model (VM) maps the $J$ predictions to a scalar reflecting the
relative importance of each engagement task. Second, configured product and
diversity constraints adjust that scalar using the candidate and the slate prefix
$\mathcal{O}_{<s}$. We denote the resulting score as $\mathrm{PL}_s(c)$. Greedy decoding then selects
\begin{equation}
o_s = \operatorname*{argmax}_{c \in \mathcal{C}_s} \mathrm{PL}_s(c).
\label{eq:greedy-selection}
\end{equation}
The score reflects the candidate's predicted engagement and policy adjustments given the selected prefix; it does not explicitly evaluate how selecting that candidate affects subsequent items. Infeasible candidates receive a score of $-\infty$ and can never be selected.
\section{System Design}
\label{sec:design}
Generative Contextual Ranking (GCR) uses an encoder--decoder architecture. The encoder summarizes the user interaction history and user-side features into a contextual user representation. The decoder combines that representation with candidate features and the slate prefix $\mathcal{O}_{<s}$ to produce contextual engagement predictions. Training and inference exercise this architecture differently. During training, teacher forcing over logged slates allows all positions to be predicted in a single parallel forward pass. At inference the decoder constructs the slate autoregressively, with the in-model policy layer reducing the predictions to a single score and selecting one candidate at each step. Because every step is a full forward pass, serving cost rather than model quality becomes the binding constraint, and the last part of this section describes the optimizations that make the design deployable.
\begin{figure}[!t]
\centering
\begin{minipage}[t]{0.52\textwidth}
\vspace{0pt}
\centering
\resizebox{0.88\linewidth}{!}{%
\begin{tikzpicture}[
    >=Stealth,
    node distance=0.45cm and 0.3cm,
    font=\sffamily\footnotesize,
    inputbox/.style={
        draw=inputbluebrd, fill=inputblue, rounded corners=3pt,
        minimum height=0.55cm, minimum width=2.5cm, align=center,
        inner sep=2pt, font=\sffamily\scriptsize},
    encbox/.style={
        draw=encodergreenbrd, fill=encodergreen, rounded corners=3pt,
        minimum height=0.55cm, minimum width=2.5cm, align=center,
        inner sep=2pt, font=\sffamily\scriptsize},
    seqbox/.style={
        draw=seqyellowbrd, fill=seqyellow, rounded corners=3pt,
        minimum height=0.5cm, minimum width=0.5cm, align=center,
        inner sep=1pt, font=\scriptsize},
    attnbox/.style={
        draw=attnpurplebrd, fill=attnpurple, rounded corners=3pt,
        minimum height=0.6cm, align=center,
        inner sep=3pt, font=\sffamily\scriptsize},
    headbox/.style={
        draw=headorangebrd, fill=headorange, rounded corners=3pt,
        minimum height=0.55cm, align=center,
        inner sep=2pt, font=\sffamily\scriptsize},
    moebox/.style={
        draw=attnpurplebrd, fill=attnpurple, rounded corners=3pt,
        minimum height=0.55cm, minimum width=4.8cm, align=center,
        inner sep=2pt, font=\sffamily\scriptsize},
    postbox/.style={
        draw=postgraybrd, fill=postgray, rounded corners=3pt,
        minimum height=0.6cm, minimum width=5.4cm, align=center,
        inner sep=3pt, font=\sffamily\scriptsize},
    outbox/.style={
        draw=outputpinkbrd, fill=outputpink, rounded corners=3pt,
        minimum height=0.45cm, minimum width=0.9cm, align=center,
        inner sep=2pt, font=\sffamily\tiny},
    fitbox/.style={rounded corners=5pt, inner sep=6pt},
    anno/.style={font=\sffamily\tiny\itshape, text=annotext},
    arr/.style={->, thick, color=gray!70},
]
\node[inputbox, minimum width=2.5cm, minimum height=0.7cm] (udensefeat) at (2.8cm, 0) {User Dense\\[-1pt]Features\strut};
\node[inputbox, minimum width=2.5cm, minimum height=0.7cm, right=0.3cm of udensefeat] (cdensefeat) {Candidate Dense\\[-1pt]Features\strut};
\node[inputbox, minimum width=2.5cm, minimum height=0.7cm, above=0.1cm of udensefeat] (usparsefeat) {User Sparse\\[-1pt]Features\strut};
\node[inputbox, minimum width=2.5cm, minimum height=0.7cm, above=0.1cm of cdensefeat] (csparsefeat) {Candidate Sparse\\[-1pt]Features\strut};
\node[inputbox, minimum width=2.5cm, minimum height=1.5cm]
     (uihfeat) at ($(usparsefeat.west)!0.5!(udensefeat.west) + (-1.55cm, 0)$)
     {UIH\\[-1pt]Features\strut};
\node[encbox, minimum width=2.5cm, minimum height=0.9cm, above=0.5cm of usparsefeat]
    (ufusearch) {User Dense \&\\[-1pt]Sparse Fuse Arch\strut};
\node[encbox, minimum width=2.5cm, minimum height=0.9cm, above=0.5cm of csparsefeat]
    (cfusearch) {Candidate Dense \&\\[-1pt]Sparse Fuse Arch\strut};
\coordinate (archmidy) at (ufusearch.center);
\node[encbox, minimum width=2.5cm, minimum height=0.9cm]
    (uihenc) at (uihfeat.center |- archmidy)
    {UIH Arch\strut};
\draw[arr] (uihfeat.north) -- (uihenc.south);
\draw[arr] (usparsefeat.north) -- (ufusearch.south);
\draw[arr] (csparsefeat.north) -- (cfusearch.south);
\draw[color=gray!70, thick]
    (udensefeat.east) -- ++(0.15cm, 0)
    |- ($(usparsefeat.north)!0.5!(ufusearch.south)$);
\draw[color=gray!70, thick]
    (cdensefeat.east) -- ++(0.15cm, 0)
    |- ($(csparsefeat.north)!0.5!(cfusearch.south)$);
\coordinate (upperCX) at ($(uihenc.north)!0.5!(ufusearch.north) + (0, 0.44cm)$);
\node[attnbox, minimum width=5.0cm, minimum height=2.2cm]
    (userhist) at ([yshift=1.3cm]upperCX) {};
\node[anchor=north, font=\sffamily\scriptsize, inner sep=2pt, text=black]
    (userhistlbl) at ([yshift=-2pt]userhist.north)
    {HSTU User History Causal Attention};
\coordinate (rowW) at ([xshift=-2.25cm, yshift=-0.6cm]userhist.center);
\coordinate (rowE) at ([xshift= 2.25cm, yshift=-0.6cm]userhist.center);
\foreach \i/\lbl/\sty in {
    1/$h_1$/seqbox,
    2/$h_2$/seqbox,
    3/$h_3$/seqbox,
    4/\dots/dots,
    5/$h_n$/seqbox,
    6/$u_1$/seqbox,
    7/$u_m$/seqbox%
}{
    \pgfmathsetmacro{\frac}{(\i-0.5)/7}
    \pgfmathsetmacro{\frac}{0.5+(\frac-0.5)*1.0}
    \ifnum\i=1  \node[seqbox]  (h1)   at ($(rowW)!\frac!(rowE)$) {\lbl}; \fi
    \ifnum\i=2  \node[seqbox]  (h2)   at ($(rowW)!\frac!(rowE)$) {\lbl}; \fi
    \ifnum\i=3  \node[seqbox]  (h3)   at ($(rowW)!\frac!(rowE)$) {\lbl}; \fi
    \ifnum\i=4  \node[font=\tiny, text=annotext] (hdots) at ($(rowW)!\frac!(rowE)$) {\lbl}; \fi
    \ifnum\i=5  \node[seqbox]  (hk)   at ($(rowW)!\frac!(rowE)$) {\lbl}; \fi
    \ifnum\i=6  \node[seqbox]  (ctx1) at ($(rowW)!\frac!(rowE)$) {\lbl}; \fi
    \ifnum\i=7  \node[seqbox]  (ctx2) at ($(rowW)!\frac!(rowE)$) {\lbl}; \fi
}
\foreach \src/\tgt in {h2/h1, h3/h2, hk/h3, ctx1/hk, ctx2/ctx1, hk/h1, ctx1/h1, ctx2/h1}{
    \draw[-{Stealth[length=2.5pt,width=2pt]}, draw=headorangebrd, line width=0.35pt]
        (\src.north) to[bend right=32] (\tgt.north);
}
\coordinate (encTop) at ([yshift=0.28cm]userhist.north);
\begin{scope}[on background layer]
\node[fitbox, draw=headorangebrd, fill=headorange!15,
      fit=(userhist)(encTop), minimum width=5.4cm, inner xsep=0pt, inner ysep=4pt,
      label={[font=\sffamily\tiny, anchor=north west,
              text=headorangebrd]north west:Encoder ($\times N_e$)}] (encoder) {};
\end{scope}
\draw[arr] (uihenc.north) -- (uihenc.north |- encoder.south);
\draw[arr] (ufusearch.north) -- (ufusearch.north |- encoder.south);
\path let \p1=(upperCX), \p2=(encoder.north) in
    node[draw=headorangebrd, fill=headorange!15, rounded corners=3pt,
         minimum width=5.4cm, minimum height=0.7cm] (candbridge)
    at (\x1, \y2+0.5cm) {};
\node[seqbox, minimum width=1.2cm, font=\sffamily\tiny, anchor=west]
    (bctok) at ([xshift=0.25cm]candbridge.west) {user history};
\node[seqbox, fill=headorange, draw=headorangebrd, right=0.18cm of bctok] (bc1) {$c_1$};
\node[seqbox, fill=headorange, draw=headorangebrd, right=0.18cm of bc1] (bc2) {$c_2$};
\node[seqbox, fill=headorange, draw=headorangebrd, right=0.18cm of bc2] (bc3) {$c_3$};
\node[seqbox, fill=headorange, draw=headorangebrd, anchor=east]
    (bcn) at ([xshift=-0.25cm]candbridge.east) {$c_C$};
\node[font=\tiny, text=annotext] (bcdots) at ($(bc3.east)!0.5!(bcn.west)$) {\dots};
\draw[arr] (cfusearch.north) |- (candbridge.east);
\path let \p2=(encoder.north) in
    node[attnbox, minimum width=5.0cm, minimum height=1.9cm] (crossattn)
    at (upperCX |- {(0,\y2+2.16cm)}) {};
\node[anchor=north, font=\sffamily\scriptsize, inner sep=2pt]
    (crosslbl) at ([yshift=-2pt]crossattn.north) {HSTU Cross Attention};
\coordinate (xtokY) at ([yshift=-0.37cm]crossattn.center);
\node[seqbox, fill=headorange, draw=headorangebrd, anchor=east]
    (xcn) at ([xshift=-0.25cm]crossattn.east |- xtokY) {$c_C$};
\node[seqbox, minimum width=1.2cm, font=\sffamily\tiny, anchor=west]
    (uctok) at ([xshift=0.25cm]crossattn.west |- xtokY) {user history};
\node[seqbox, fill=headorange, draw=headorangebrd, right=0.18cm of uctok] (xc1) {$c_1$};
\node[seqbox, fill=headorange, draw=headorangebrd, right=0.18cm of xc1] (xc2) {$c_2$};
\node[seqbox, fill=headorange, draw=headorangebrd, right=0.18cm of xc2] (xc3) {$c_3$};
\node[font=\tiny, text=annotext] (xcdots) at ($(xc3.east)!0.5!(xcn.west)$) {\dots};
\foreach \src in {xc1, xc2, xc3, xcn}{
    \draw[-{Stealth[length=3.5pt,width=3pt]}, draw=attnpurplebrd!80, line width=0.5pt]
        (\src.north) to[bend right=24] (uctok.north);
}
\path let \p1=(upperCX), \p2=(crossattn.north) in
    node[attnbox, minimum width=5.0cm, minimum height=2.2cm] (attn)
    at (\x1, \y2+1.25cm) {};
\node[anchor=north, font=\sffamily\scriptsize, inner sep=2pt]
    (attnlbl) at ([yshift=-2pt]attn.north) {HSTU Causal Attention};
\coordinate (arowW) at ([xshift=-2.25cm,yshift=-0.52cm]attn.center);
\coordinate (arowE) at ([xshift= 2.25cm,yshift=-0.52cm]attn.center);
\foreach \i/\lbl/\nn in {
    1/$c'_1$/ac1,
    2/$c'_2$/ac2,
    3/$c'_3$/ac3,
    4/$c'_4$/ac4,
    5/\dots/acdots,
    6/$c'_C$/acn%
}{
    \pgfmathsetmacro{\frac}{(\i-0.5)/6}
    \ifnum\i=5
        \node[font=\tiny, text=annotext] (\nn) at ($(arowW)!\frac!(arowE)$) {\lbl};
    \else
        \node[seqbox, fill=headorange, draw=headorangebrd] (\nn) at ($(arowW)!\frac!(arowE)$) {\lbl};
    \fi
}
\foreach \src/\dst in {%
    ac2/ac1,
    ac3/ac1, ac3/ac2,
    ac4/ac1, ac4/ac2, ac4/ac3,
    acn/ac1, acn/ac2, acn/ac3, acn/ac4%
}{
    \draw[-{Stealth[length=3.5pt,width=3pt]}, draw=headorangebrd, line width=0.5pt]
        (\src.north) to[bend right=35] (\dst.north);
}
\coordinate (dec_top) at ([yshift=12pt]attn.north);
\coordinate (dec_bot) at ([yshift=-6pt]crossattn.south);
\begin{scope}[on background layer]
\node[fitbox, draw=headorangebrd, fill=headorange!15,
      fit=(attn)(crossattn)(dec_top)(dec_bot),
      minimum width=5.4cm, inner xsep=0pt, inner ysep=0pt,
      label={[font=\sffamily\tiny, anchor=north west,
              text=headorangebrd]north west:Decoder ($\times N_d$)}] (decoder) {};
\end{scope}
\path let \p1=(upperCX), \p2=(decoder.north) in
    node[draw=headorangebrd, fill=headorange!15, rounded corners=3pt,
         minimum width=5.4cm, minimum height=0.7cm] (candrow)
    at (\x1, \y2+0.5cm) {};
\foreach \i/\lbl/\nn in {
    1/$c''_1$/ec1,
    2/$c''_2$/ec2,
    3/$c''_3$/ec3,
    4/$c''_4$/ec4,
    5/\dots/ecdots,
    6/$c''_C$/ecn%
}{
    \pgfmathsetmacro{\frac}{(\i-0.5)/6}
    \ifnum\i=5
        \node[font=\tiny, text=annotext] (\nn) at ($(candrow.west)!\frac!(candrow.east)$) {\lbl};
    \else
        \node[seqbox, fill=headorange, draw=headorangebrd] (\nn) at ($(candrow.west)!\frac!(candrow.east)$) {\lbl};
    \fi
}
\path let \p1=(upperCX), \p2=(candrow.north) in
    node[moebox, minimum width=5.0cm, minimum height=0.8cm] (moe) at (\x1, \y2+0.832cm) {MoE / MMoE};
\coordinate (taskrow_y) at ([yshift=0.25cm]moe.north);
\foreach \i/\lbl/\nn in {
    1/$t_1$/th1,
    2/$t_2$/th2,
    3/$t_3$/th3,
    4/\dots/thdots,
    5/$t_J$/thk%
}{
    \pgfmathsetmacro{\frac}{(\i-0.5)/5}
    \ifnum\i=4
        \node[font=\tiny, text=annotext] (\nn) at ($(moe.north west)!\frac!(moe.north east)+(0,0.525cm)$) {\lbl};
    \else
        \node[headbox, minimum width=0.8cm] (\nn) at ($(moe.north west)!\frac!(moe.north east)+(0,0.525cm)$) {\lbl};
    \fi
}
\coordinate (overarch_top) at ([yshift=12pt]th1.north);
\coordinate (overarch_bot) at ([yshift=-8pt]moe.south);
\begin{scope}[on background layer]
\node[fitbox, draw=headorangebrd, fill=headorange!15,
      fit=(th1)(thk)(moe)(overarch_top)(overarch_bot),
      minimum width=5.4cm, inner xsep=0pt, inner ysep=0pt,
      label={[font=\sffamily\tiny, anchor=north west,
              text=headorangebrd]north west:Prediction Head}] (overarch) {};
\end{scope}
\node[draw=seqyellowbrd, fill=seqyellow, rounded corners=10pt,
      minimum height=0.7cm, minimum width=1.6cm, align=center,
      font=\sffamily\scriptsize]
    (loss) at ([xshift=1.5cm]overarch.east |- th1) {Task Losses};
\draw[arr] (overarch.east |- th1) -- (loss.west);
\coordinate (train_bl) at ([shift={(-8pt,-4pt)}]uihenc.south west);
\coordinate (train_br) at ([shift={(8pt,-4pt)}]cfusearch.south east);
\coordinate (train_top) at ([yshift=14pt]overarch.north);
\begin{pgfonlayer}{deepbg}
\node[fitbox, draw=encodergreenbrd!60, fill=fittrainable,
      fit=(attn)(overarch)(candrow)(encoder)(uihenc)(ufusearch)(cfusearch)(train_bl)(train_br)(train_top),
      inner sep=0pt,
      label={[font=\sffamily\scriptsize, anchor=north west,
              text=encodergreenbrd!80!black]north west:Trainable}] (trainable) {};
\end{pgfonlayer}
\end{tikzpicture}
}
\par\smallskip{\small\textbf{(a)} Training architecture.\par}
\end{minipage}\hfill
\begin{minipage}[t]{0.48\textwidth}
\vspace{0pt}
\centering
\begin{minipage}[t]{\linewidth}
\centering
\resizebox{\linewidth}{!}{%
\begin{tikzpicture}[
    >=Stealth,
    node distance=0.45cm and 0.3cm,
    font=\sffamily\footnotesize,
    inputbox/.style={
        draw=inputbluebrd, fill=inputblue, rounded corners=3pt,
        minimum height=0.55cm, minimum width=2.5cm, align=center,
        inner sep=2pt, font=\sffamily\scriptsize},
    encbox/.style={
        draw=encodergreenbrd, fill=encodergreen, rounded corners=3pt,
        minimum height=0.55cm, minimum width=2.5cm, align=center,
        inner sep=2pt, font=\sffamily\scriptsize},
    seqbox/.style={
        draw=seqyellowbrd, fill=seqyellow, rounded corners=3pt,
        minimum height=0.5cm, minimum width=0.5cm, align=center,
        inner sep=1pt, font=\scriptsize},
    attnbox/.style={
        draw=attnpurplebrd, fill=attnpurple, rounded corners=3pt,
        minimum height=0.6cm, align=center,
        inner sep=3pt, font=\sffamily\scriptsize},
    headbox/.style={
        draw=headorangebrd, fill=headorange, rounded corners=3pt,
        minimum height=0.55cm, align=center,
        inner sep=2pt, font=\sffamily\scriptsize},
    moebox/.style={
        draw=attnpurplebrd, fill=attnpurple, rounded corners=3pt,
        minimum height=0.55cm, minimum width=4.8cm, align=center,
        inner sep=2pt, font=\sffamily\scriptsize},
    postbox/.style={
        draw=postgraybrd, fill=postgray, rounded corners=3pt,
        minimum height=0.6cm, minimum width=5.4cm, align=center,
        inner sep=3pt, font=\sffamily\scriptsize},
    outbox/.style={
        draw=outputpinkbrd, fill=outputpink, rounded corners=3pt,
        minimum height=0.45cm, minimum width=0.9cm, align=center,
        inner sep=2pt, font=\sffamily\tiny},
    fitbox/.style={rounded corners=5pt, inner sep=6pt},
    anno/.style={font=\sffamily\tiny\itshape, text=annotext},
    arr/.style={->, thick, color=gray!70},
]
\node[attnbox, minimum width=7.8cm, minimum height=2.2cm, anchor=south]
    (attn) at (0,0) {};
\node[anchor=north west, font=\sffamily\scriptsize, text=black]
    at ([xshift=4pt, yshift=-3pt]attn.north west) {HSTU Cross/Causal Attention};
\node[draw=seqyellowbrd, fill=seqyellow!15, rounded corners=3pt,
      minimum width=3.5cm, minimum height=0.7cm, anchor=south west] (seqrow)
    at ([xshift=0.125cm, yshift=0.45cm]attn.south west) {};
\node[seqbox, minimum width=1.5cm, font=\sffamily\tiny, anchor=west] (uhblk)
    at ([xshift=0.1cm]seqrow.west) {user history};
\node[seqbox, fill=outputpink, draw=outputpinkbrd, right=0.1cm of uhblk] (so1) {$o_1$};
\node[seqbox, fill=outputpink, draw=outputpinkbrd, right=0.1cm of so1] (so2) {$o_2$};
\node[seqbox, draw=outputpinkbrd, fill=outputpink, font=\scriptsize\bfseries, right=0.1cm of so2] (sq) {?};
\foreach \src/\dst in {so1/uhblk, so2/uhblk, sq/uhblk}{
    \draw[-{Stealth[length=3.5pt,width=3pt]}, draw=attnpurplebrd!80, line width=0.5pt]
        (\src.north) to[bend right=35] (\dst.north);
}
\foreach \src/\dst in {so2/so1, sq/so1, sq/so2}{
    \draw[-{Stealth[length=3.5pt,width=3pt]}, draw=headorangebrd, line width=0.5pt]
        (\src.north) to[bend right=35] (\dst.north);
}
\node[draw=headorangebrd, fill=headorange!15, rounded corners=3pt,
      minimum width=3.8cm, minimum height=0.7cm, anchor=west] (candbox)
    at ([xshift=0.25cm]seqrow.east) {};
\node[seqbox, fill=headorange, draw=headorangebrd, anchor=west] (cc1)
    at ([xshift=0.15cm]candbox.west) {$c_1$};
\node[seqbox, fill=headorange, draw=headorangebrd, right=0.1cm of cc1] (cc2) {$c_2$};
\node[seqbox, fill=headorange, draw=headorangebrd, right=0.1cm of cc2] (cc3) {$c_3$};
\node[seqbox, fill=headorange, draw=headorangebrd, right=0.1cm of cc3] (cc4) {$c_4$};
\node[font=\tiny, text=annotext, right=0.05cm of cc4] (ccdots) {\dots};
\node[seqbox, fill=headorange, draw=headorangebrd, right=0.05cm of ccdots] (ccK) {$c_K$};
\draw[-{Stealth[length=3.5pt,width=3pt]}, draw=attnpurplebrd!80, line width=0.5pt]
    (candbox.north) to[bend right=24] (uhblk.north);
\foreach \t in {so1, so2, sq}{
    \draw[-{Stealth[length=3.5pt,width=3pt]}, draw=headorangebrd, line width=0.5pt]
        (candbox.north) to[bend right=24] (\t.north);
}
\path let \p1=(attn.center), \p2=(attn.north) in
    node[draw=headorangebrd, fill=headorange!15, rounded corners=3pt,
         minimum width=5.4cm, minimum height=0.7cm] (candrow)
    at (\x1, \y2+0.55cm) {};
\foreach \i/\lbl/\nn in {
    1/$c''_1$/ec1,
    2/$c''_2$/ec2,
    3/$c''_3$/ec3,
    4/$c''_4$/ec4,
    5/\dots/ecdots,
    6/$c''_K$/ecn%
}{
    \pgfmathsetmacro{\frac}{(\i-0.5)/6}
    \ifnum\i=5
        \node[font=\tiny, text=annotext] (\nn) at ($(candrow.west)!\frac!(candrow.east)$) {\lbl};
    \else
        \node[seqbox, fill=headorange, draw=headorangebrd] (\nn) at ($(candrow.west)!\frac!(candrow.east)$) {\lbl};
    \fi
}
\draw[arr] (candbox.north) -- (candbox.north |- candrow.south);
\path let \p1=(attn.center), \p2=(candrow.north) in
    node[attnbox, minimum width=5.4cm] (overarch) at (\x1, \y2+0.55cm) {Prediction Head};
\coordinate (train_bl) at ([shift={(-0.25cm,-4pt)}]attn.south west);
\coordinate (train_br) at ([shift={(0.25cm,-4pt)}]attn.south east);
\coordinate (train_top) at ([yshift=14pt]overarch.north);
\begin{pgfonlayer}{deepbg}
\node[fitbox, draw=encodergreenbrd!60, fill=fittrainable,
      fit=(attn)(overarch)(uhblk)(sq)(candrow)(train_bl)(train_br)(train_top),
      inner sep=0pt,
      label={[font=\sffamily\scriptsize, anchor=north west,
              text=encodergreenbrd!80!black]north west:Model}] (trainable) {};
\end{pgfonlayer}
\path let \p1=(attn.center) in
    node[postbox] (policy) at (\x1, 0 |- {$(overarch.north)+(0,1.3cm)$}) {Policy Layer};
\draw[arr] (overarch.north) -- (policy.south);
\coordinate (nt_top) at ([yshift=12pt]policy.north);
\coordinate (nt_bot) at ([yshift=-6pt]policy.south);
\begin{pgfonlayer}{deepbg}
\node[fitbox, draw=postgraybrd!60, fill=fitnontrainable,
      fit=(policy)(nt_top)(nt_bot),
      inner xsep=8pt, inner ysep=0pt,
      label={[font=\sffamily\scriptsize, anchor=north west,
              text=postgraybrd!80!black]north west:Non-Trainable}] (nontrainable) {};
\end{pgfonlayer}
\node[seqbox, fill=outputpink, draw=outputpinkbrd]
    (o1) at ([xshift=0.6cm]nontrainable.east |- nontrainable.center) {$o_1$};
\node[seqbox, fill=outputpink, draw=outputpinkbrd, right=0.08cm of o1] (o2) {$o_2$};
\node[seqbox, fill=outputpink, draw=outputpinkbrd, right=0.08cm of o2, font=\scriptsize\bfseries] (oq) {?};
\draw[arr, rounded corners=3pt]
    (nontrainable.north) -- ++(0,0.4cm) -| (oq.north);
\coordinate (fblow) at ([yshift=-0.25cm]candbox.south);
\draw[arr, rounded corners=3pt]
    (oq.south) -- (oq.south |- fblow) -- (sq |- fblow) -- (sq.south);
\path let \p1=(oq.center), \p2=(sq.east) in
    node[anno, rotate=-90] at (\x1+0.18cm, {0.5*(\y1+\y2)})
    {for decoding step in $1\!:\!S$};
\end{tikzpicture}
}
\par\smallskip{\small\textbf{(b)} Autoregressive inference.\par}
\end{minipage}
\vspace{0.75em}
\begin{minipage}[t]{\linewidth}
\centering
\resizebox{0.85\linewidth}{!}{%
\begin{tikzpicture}[
    font=\sffamily\scriptsize,
    cell/.style={draw=black!55, line width=0.25pt, minimum size=0.52cm,
                 inner sep=0pt, outer sep=0pt},
    on/.style ={cell, fill=attnpurple},
    off/.style={cell, fill=white},
]
\def\n{5}    
\def\m{2}    
\def\C{4}    
\pgfmathtruncatemacro{\E}{\n+\m}
\pgfmathtruncatemacro{\N}{\E+\C}
\def\s{0.56}
\foreach \i in {1,...,\N}{
  \foreach \j in {1,...,\N}{
    \pgfmathtruncatemacro{\rowIsEnc}{\i<=\E ? 1 : 0}
    \pgfmathtruncatemacro{\colIsEnc}{\j<=\E ? 1 : 0}
    \pgfmathtruncatemacro{\val}{
      (\rowIsEnc==1 && \colIsEnc==1 && \j<=\i) ? 1 :
      (\rowIsEnc==0 && \colIsEnc==1) ? 1 :
      (\rowIsEnc==0 && \colIsEnc==0 && \j<=\i) ? 1 : 0
    }
    \pgfmathsetmacro{\x}{(\j-1)*\s}
    \pgfmathsetmacro{\y}{-(\i-1)*\s}
    \ifnum\val=1 \node[on] at (\x,\y) {};
    \else        \node[off] at (\x,\y) {};
    \fi
  }
}
\pgfmathsetmacro{\ytop}{0.5*\s}
\pgfmathsetmacro{\ybot}{-(\N-0.5)*\s}
\pgfmathsetmacro{\xleft}{-0.5*\s}
\pgfmathsetmacro{\xright}{(\N-0.5)*\s}
\pgfmathsetmacro{\xdiv}{\E*\s - 0.5*\s}
\pgfmathsetmacro{\ydiv}{-\E*\s + 0.5*\s}
\draw[black!70, line width=0.9pt] (\xdiv, \ytop) -- (\xdiv, \ybot);
\draw[black!70, line width=0.9pt] (\xleft, \ydiv) -- (\xright, \ydiv);
\pgfmathsetmacro{\labelup}{\ytop + 0.18}
\pgfmathsetmacro{\labelleft}{\xleft - 0.18}
\foreach \k in {1,...,\N}{
  \pgfmathsetmacro{\xk}{(\k-1)*\s}
  \pgfmathsetmacro{\yk}{-(\k-1)*\s}
  \ifnum\k>\E
    \pgfmathtruncatemacro{\ck}{\k-\E}
    \ifnum\ck=\C
      \def\lbl{$c_{C}$}
    \else
      \edef\lbl{$c_{\ck}$}
    \fi
  \else
    \ifnum\k>\n
      \pgfmathtruncatemacro{\uk}{\k-\n}
      \ifnum\uk=\m
        \def\lbl{$u_{m}$}
      \else
        \edef\lbl{$u_{\uk}$}
      \fi
    \else
      \ifnum\k=\n
        \def\lbl{$h_{n}$}
      \else
        \edef\lbl{$h_{\k}$}
      \fi
    \fi
  \fi
  \node[font=\sffamily\tiny] at (\xk, \labelup) {\lbl};
  \node[font=\sffamily\tiny] at (\labelleft, \yk) {\lbl};
}
\pgfmathsetmacro{\keylabely}{\labelup + 0.24}
\pgfmathsetmacro{\qlabelx}{\labelleft - 0.36}
\pgfmathsetmacro{\Cidall}{(\N-1)*\s/2}
\node[font=\sffamily\scriptsize] at (\Cidall, \keylabely) {key $j \longrightarrow$};
\node[font=\sffamily\scriptsize, rotate=90] at (\qlabelx, -\Cidall)
    {$\longleftarrow$ query $i$};
\pgfmathsetmacro{\brtop}{\keylabely + 0.28}
\pgfmathsetmacro{\encLx}{-0.5*\s + 0.02}
\pgfmathsetmacro{\encRx}{\xdiv - 0.02}
\pgfmathsetmacro{\decLx}{\xdiv + 0.02}
\pgfmathsetmacro{\decRx}{(\N-0.5)*\s - 0.02}
\draw[black!70, line width=0.5pt] (\encLx, \brtop) -- (\encRx, \brtop);
\draw[black!70, line width=0.5pt] (\decLx, \brtop) -- (\decRx, \brtop);
\node[font=\sffamily\tiny, anchor=south]
    at ({0.5*(\encLx+\encRx)}, \brtop+0.02) {encoder tokens};
\node[font=\sffamily\tiny, anchor=south]
    at ({0.5*(\decLx+\decRx)}, \brtop+0.02) {decoder tokens};
\pgfmathsetmacro{\encCx}{ (\E-1)*\s/2 }
\pgfmathsetmacro{\encCy}{-(\E-1)*\s/2 }
\pgfmathsetmacro{\decCx}{ \E*\s + (\C-1)*\s/2 }
\pgfmathsetmacro{\decCy}{-\E*\s - (\C-1)*\s/2 }
\node[font=\sffamily\tiny\bfseries, text=annotext, align=center]
    at (\encCx, \encCy) {encoder\\self-attn};
\node[font=\sffamily\tiny\bfseries, text=annotext, align=center]
    at (\encCx, \decCy) {cross-attn to\\encoder output};
\node[font=\sffamily\tiny\bfseries, text=annotext, align=center]
    at (\decCx, \decCy) {decoder\\self-attn};
\end{tikzpicture}
}
\par\smallskip{\small\textbf{(c)} Training-time attention mask.\par}
\end{minipage}
\end{minipage}
\vspace{0.25em}
{\centering\scriptsize
\begin{tabular}{@{}r@{\,=\,}l@{\qquad}r@{\,=\,}l@{\qquad}r@{\,=\,}l@{}}
$u_i$ & user token & $h_i$ & UIH token & $c_i$ & candidate \\
$c'_i$ & candidate after cross-attention & $c''_i$ & candidate after causal attention & $t_j$ & task head \\
$o_s$ & output at position $s$ &
\tikz[baseline=-0.6ex]{\draw[-{Stealth[length=3pt,width=2.5pt]}, draw=attnpurplebrd!80, line width=0.5pt] (0.45,0) to[bend right=40] (0,0);} & cross-attention &
\tikz[baseline=-0.6ex]{\draw[-{Stealth[length=3pt,width=2.5pt]}, draw=headorangebrd, line width=0.5pt] (0.45,0) to[bend right=40] (0,0);} & causal attention \\
\tikz[baseline=-0.6ex]{\node[draw=black!55, line width=0.25pt, minimum size=0.22cm, inner sep=0pt, fill=attnpurple] {};} & attention allowed &
\tikz[baseline=-0.6ex]{\node[draw=black!55, line width=0.25pt, minimum size=0.22cm, inner sep=0pt, fill=white] {};} & masked out & \multicolumn{2}{c}{} \\
\end{tabular}\par}
\caption{GCR training and inference. \textbf{(a)} Teacher-forced training computes all impressed-item predictions in one parallel forward pass. \textbf{(b)} Inference-time decoding loop (simplified). The encoder and the two HSTU attention blocks of Figure~\ref{fig:gcr-overview}(a) are abstracted into a single HSTU Cross/Causal Attention layer. Candidates cross-attend to user history (purple) and causally attend to the prior-output prefix $\mathcal{O}_{<s}$ (orange); the policy layer selects the next $o_s$ and feeds it back into the query slot. \textbf{(c)} The training-time attention mask separates encoder and decoder tokens and enforces causal attention among impressed candidates.}
\label{fig:gcr-overview}
\end{figure}
\subsection{Model Architecture}
\label{sec:architecture}
\subsubsection{Input Representation}
The model consumes three inputs, namely the user interaction history (UIH),
user-side features, and candidate-side features. The UIH is a chronological
sequence of previously engaged items together with their associated engagement
signals, and each item ID is mapped to an embedding through a lookup table.
User-side features remain constant across candidates within a request, whereas
candidate-side features vary by candidate. Sparse and dense features on each
side are processed by their respective modules and fused into a user
representation and a per-candidate representation.
\subsubsection{Encoder and Decoder Architecture}
The encoder applies $N_e$ Hierarchical Sequential Transduction Unit
(HSTU)~\citep{zhai2024actions} self-attention layers to the concatenation of the
$n$ UIH tokens $h_1,\ldots,h_n$ and the $m$ fused user-side tokens
$u_1,\ldots,u_m$. Its output is the contextual user representation that
conditions the decoder.
The decoder applies $N_d$ HSTU-based layers to the fused candidate
representations. It operates directly over the candidates in $\mathcal{C}$
rather than generating intermediate identifiers. Each candidate attends in two
ways. It cross-attends to the encoder output, which captures its affinity with
the user context, and it causally attends to the slate prefix, which captures
its relationship to the items already selected. At inference this applies to the
remaining candidates $\mathcal{C}_s$ at step $s$, and at training it applies to
all impressed positions at once under a causal mask. The training-time attention
pattern is shown in Figure~\ref{fig:gcr-overview}(c).
\subsection{Training}
\label{sec:training}
Let $\tilde{\mathcal{O}} = (\tilde{o}_1,\ldots,\tilde{o}_M)$ denote the ordered
sequence of $M$ impressed candidates in a logged request, that is, the items
actually shown to the user, where each $\tilde{o}_s \in \mathcal{C}$. A training
example contains only $\tilde{\mathcal{O}}$, with $M < K$, rather than the full
candidate pool the model decodes over at inference. Because the logged sequence
is known, teacher forcing conditions the prediction at position $s$ on the logged
prefix $\tilde{\mathcal{O}}_{<s} = (\tilde{o}_1,\ldots,\tilde{o}_{s-1})$. A causal
attention mask allows the model to compute predictions at all $M$ positions in a
single parallel forward pass, as shown in Figures~\ref{fig:gcr-overview}(a)
and~\ref{fig:gcr-overview}(c).
\subsubsection{Prediction Head}
The HSTU decoder output and the dense-feature projection are combined and passed
through a shared expert layer followed by a Multi-gate Mixture-of-Experts
(MMoE)~\citep{ma2018modeling, shazeer2017outrageously}. Learned gates over the
shared experts produce one representation per task, each of which is processed by
a dedicated prediction head to yield $\hat{\mathbf{y}}$.
\subsubsection{Training Objective}
The objective averages the loss within each task and then sums across tasks,
\begin{equation}
\label{eq:training-objective}
\mathcal{L}
= \sum_{j=1}^{J}\frac{\lambda_j}{B_j}\sum_{b=1}^{B_j}
\ell_j\bigl(\hat{y}_{b,j}, y_{b,j}\bigr).
\end{equation}
In Equation~\ref{eq:training-objective}, $B_j$ is the number of batch elements
carrying a valid label for task $j$, $\lambda_j$ is the per-task weight, and
$\ell_j$ is binary cross-entropy for classification tasks and squared error for
regression tasks. Averaging within a task before summing keeps the contribution
of each task independent of how many elements happen to be labelled for it.
\subsection{Inference}
\label{sec:inference}
At inference, GCR applies Equation~\ref{eq:greedy-selection} sequentially until
the slate is complete. Each selected item is removed from the candidate pool and
appended to the slate prefix, as shown in Figure~\ref{fig:gcr-overview}(b). We
use greedy decoding for its latency efficiency.
\subsubsection{Training--Inference Mismatch}
Although teacher forcing allows predictions at all training positions to be
computed in parallel, it creates a mismatch with autoregressive inference.
Training predictions condition on the logged prefix $\tilde{\mathcal{O}}_{<s}$,
whereas inference predictions condition on the prefix $\mathcal{O}_{<s}$ produced
by the model's own selections. This distribution shift is known as exposure
bias~\citep{ranzato2016sequence}. Three properties of our setting limit its
practical impact.
\begin{itemize}
    \item \textbf{Closed candidate set.} The model selects from a fixed pool of
    $K$ candidates already filtered by the upstream ranker. Any item the model
    places at a given position during inference was a plausible occupant of that
    position during training, so the shift is limited to permutations of a small
    known set rather than an open vocabulary.
    \item \textbf{Conditional prediction, not imitation.} The training objective
    predicts engagement \textit{given} a prefix rather than reproducing the
    logged ordering. Learned conditionals, such as engagement decreasing after
    topically redundant content, hold regardless of which system assembled the
    prefix.
    \item \textbf{Short decoding horizon.} A shorter slate incurs less drift,
    whereas a longer slate amortizes computation and saves resources. We tune the
    slate length to balance these two effects, bounding the horizon over which
    errors can compound. The appropriate slate length depends on the stage at which GCR is deployed, and needs to be tuned.
\end{itemize}
{\sloppy
\subsection{In-Model Policy Execution}
\label{sec:policy}
The policy layer defined in Section~\ref{subsec:policylayer} is evaluated at
  every decoding step. In conventional serving architectures, this logic
  runs outside the neural model graph, often on the CPU or in a separate service.
  Retaining this boundary would introduce one synchronization or RPC boundary per
  decoding step---up to $S$ round trips for a slate of length $S$---making
  autoregressive serving impractical under production latency constraints.
We instead implement both policy stages as vectorized, GPU-resident tensor
  operations in the same compiled serving graph as the decoder. This eliminates
  calls to external policy services while preserving the scoring and constraint
  behavior.
}
{\sloppy
\subsection{Inference Optimization}
\label{sec:inferenceopt}
Autoregressive decoding multiplies the cost of a single forward pass by the slate
length $S$. A direct implementation of GCR with an in-model policy layer runs
roughly an order of magnitude below the throughput of the production system it
replaces, so closing that gap is a deployment requirement rather than an
optimization. We do so through four techniques, namely KV caching, batched
inference, multi-forward dynamic pagination, and ahead-of-time graph compilation.
\subsubsection{KV Cache}
\label{sec:kvcache}
The encoder output and each candidate's cross-attention representation over the
UIH do not change across decoding steps and can be reused. We also cache the key
and value projections for the existing slate prefix. At each step, the selected
item's key--value state is appended to the cache, and the remaining candidates
are rescored against the updated prefix. The only work that is genuinely new at
each step is the attention of the remaining candidates to the item just added.
\subsubsection{Batched Inference}
\label{sec:batched}
Batched inference processes multiple requests together to increase throughput. A
batch is dispatched when it reaches the maximum batch size or when the maximum
waiting time elapses, whichever occurs first. The waiting time bounds the
queueing delay that batching would otherwise add to latency.
\subsubsection{Multi-Forward Dynamic Pagination}
\label{sec:multiforward}
The number of decoding steps a request should use is not fixed. Fewer steps
produce shorter slates, which lowers per-request latency but raises request
frequency, whereas more steps amortize the encoder computation and the KV cache
across a longer slate and lower total capacity cost. Rather than execute the
maximum number of steps for every request, multi-forward dynamic pagination
provides length-specific execution paths over the same model weights, so no
separate models are required. Each request takes the path matching its requested
slate length, allowing the trade-off above to be set per surface or per user
cohort. Section~\ref{sec:aot} describes how each supported path is compiled for
serving.
\subsubsection{Ahead-of-Time Graph Compilation}
\label{sec:aot}
We compile the full serving graph into optimized native code before
deployment~\citep{ansel2024pytorch}, removing Python dispatch overhead and
enabling operator fusion and shape-specialized kernels. Ahead-of-time compilers
assume a static dataflow graph over fixed-shape tensors, and GCR violates that
assumption in three ways. The decoding loop is a loop, the configured policy
operations carry data-dependent branches, and candidate counts and configuration
sizes are known only at run time. We address these in turn.
\textbf{Static unrolling.} Each supported slate length fixes the number of
decoding steps, so the corresponding execution path from
Section~\ref{sec:multiforward} is unrolled at compile time into a single
fixed-shape artifact.
\textbf{Branch-free rule evaluation.} Conditional policy logic is expressed as
data-parallel tensor algebra. Conditions become boolean masks, alternatives are
combined with elementwise selection, and constraints apply additive or
multiplicative score adjustments, including the $-\infty$ masking of hard
constraints. This removes data-dependent branching from the compiled graph.
\textbf{Bounded dynamic shapes.} Candidate counts and policy-configuration sizes
vary at run time, which would otherwise force the compiler onto a slow
dynamic-shape path. We annotate both with compile-time upper bounds, which lets
the compiler emit specialized kernels while still accepting variable-sized inputs
at run time.
Together, these techniques place the per-request-configurable policy layer and
the neural decoder inside one compiled serving graph.
Section~\ref{sec:throughput} reports their cumulative throughput impact.
}
{\sloppy
\section{Experiments}
\label{sec:experiments}
\subsection{Experimental Setup}
We evaluate Generative Contextual Ranking on two datasets, an in-house dataset from a large-scale short-form video platform, and KuaiRand~\citep{gao2022kuairand}, a public recommendation benchmark. We run three evaluations on the in-house dataset. The first measures offline prediction quality, comparing context-aware GCR against the context-free pointwise LSR baseline, with both models trained on the same data. The second measures online engagement, deploying the full system as a post-LSR reranking stage and A/B testing it against the existing late-stage reranker over the same candidate set. The third measures serving throughput under controlled load testing on the production traffic mix, quantifying the contribution of each inference optimization from Section~\ref{sec:inferenceopt} and establishing that GCR can be deployed within the same GPU capacity as the system it replaces. On KuaiRand we compare GCR against depth-matched HSTU baselines trained under identical settings, which isolates the contribution of slate-aware conditioning in a setting others can reproduce. We also compare against Seq2Slate. All metrics reported from the in-house dataset are directionally accurate but lightly perturbed for confidentiality, whereas KuaiRand results are reported unmodified. All offline and online results are statistically significant unless otherwise noted.
{\sloppy
\subsection{In-House Dataset}
\subsubsection{Offline Results}
Prediction quality is measured using Normalized Entropy
(NE)~\citep{he2014practical}, defined as the ratio of the model's cross-entropy
loss to the background entropy of the label $y$,
\begin{equation}
\mathrm{NE}(p, y) = \frac{\mathrm{CrossEntropy}(p, y)}{\mathrm{Entropy}(y)}
\label{eq:normalized-entropy}
\end{equation}
where $p$ is the model's predicted probability. Lower NE indicates better
performance, and $\Delta\mathrm{NE} < 0$ means the model outperforms the
baseline. We use NE rather than AUC because NE directly reflects calibration
quality, and because it is the standard offline metric for engagement prediction
in industrial systems owing to its consistency with online outcomes. At our
scale, a relative NE reduction of 0.05\% is considered statistically and
practically significant.
We compare GCR against the pointwise LSR baseline on a held-out evaluation set
spanning billions of samples across three primary engagement prediction tasks,
denoted Tasks A, B, and C. Both models are trained on the same data, which makes
per-task NE a well-defined comparison. A direct offline comparison against the
listwise evaluator is not feasible, because it is trained on list-level aggregate
labels such as total watch time over a slate, drawn from a separate data
pipeline, which renders per-task NE ill-defined between the two systems.
Table~\ref{tab:offline} reports NE gains broken down by slate position, which examines how the improvement varies with the amount of preceding slate context. Positions are numbered from
one, so position 1 carries no preceding context. At
position 1, GCR nonetheless achieves modest NE improvements over the pointwise
baseline, attributable to its additional decoder layers and richer feature
interactions rather than to context. The gains grow substantially at later
positions, and for all three tasks the NE improvement beyond position 5 is
roughly 7--10$\times$ larger than at the first position. This pattern is
consistent with contextual conditioning supplying additional predictive signal as
the slate grows, since at position $s$ the model attends to all $s-1$ preceding
items and can account for inter-item effects such as topical redundancy and
complementarity that are invisible to a pointwise scorer.
}
{\sloppy
\subsubsection{Online Results}
We evaluate the complete GCR system through an online A/B test on a large-scale
  short-form video platform. GCR operates as a post-LSR reranker: it receives the
  top-$K$ candidates produced by LSR and constructs the final slate
  autoregressively, applying the in-model policy layer at every decoding step.
  The production baseline follows the generator--evaluator framework
  of~\citet{wang2019sequential}. Its generators construct multiple candidate
  slates from the same top-$K$ input by applying score perturbations and business
  constraints. A learned listwise evaluator then scores these slates and selects
  the one with the highest predicted utility. Using the same upstream candidate
  set ensures that the experiment measures the effect of slate construction and
  reranking rather than differences in retrieval. Table~\ref{tab:online}
  summarizes the results.
  GCR improves watch time and view count, indicating greater content
  consumption, while gains in reshares and follows show that the improvement
  extends to downstream engagement actions. Collectively, these results show that the complete GCR system improves multiple dimensions of
  online engagement rather than only the primary optimization metric.
\begin{table}[h]
\centering
\begin{minipage}[t]{0.60\textwidth}
\centering
\caption{NE gain (\%) of GCR over pointwise LSR by slate position. Lower is better.}
\label{tab:offline}
\vspace{0.5em}
\begin{tabular}{@{}lcccc@{}}
\toprule
\textbf{Task} & \textbf{Pos 1} & \textbf{Pos 2--5} & \textbf{Pos $>$ 5} & \textbf{Overall} \\
\midrule
Task A & $-0.13$ & $-0.47$ & $-0.92$ & $-0.58$ \\
Task B & $-0.09$ & $-0.41$ & $-0.73$ & $-0.48$ \\
Task C & $-0.19$ & $-1.08$ & $-1.97$ & $-1.31$ \\
\bottomrule
\end{tabular}
\end{minipage}\hfill
\begin{minipage}[t]{0.36\textwidth}
\centering
\caption{Online A/B: GCR vs generator-evaluator.}
\label{tab:online}
\vspace{0.5em}
\begin{tabular}{lc}
\toprule
\textbf{Metric} & \textbf{$\Delta$ (\%)} \\
\midrule
Watch Time & $+0.60$ \\
View Count & $+0.23$ \\
Reshare & $+2.84$ \\
Follow & $+4.85$ \\
\bottomrule
\end{tabular}
\end{minipage}
\end{table}
\subsubsection{Inference Throughput Optimization}
\label{sec:throughput}
Autoregressive slate construction introduces substantial serving overhead
  because a naive implementation performs a decoder evaluation at every slate
  position. We measure the cumulative effect of the optimizations introduced in
  Section~\ref{sec:inferenceopt} under controlled load.
  Throughput is measured in completed requests per second (QPS). All
  configurations use the same hardware, query set, and distribution of requested slate lengths. Table~\ref{tab:throughput} reports
  QPS relative to the naive GCR implementation, whose throughput is normalized
  to $1$.
  On the same production traffic and serving machines, optimized GCR achieved throughput comparable to the production reranker while meeting the production latency requirement.
\begin{table}[h] \centering \caption{Cumulative QPS improvement over na\"ive GCR, normalized to $1$.} \label{tab:throughput} \vspace{0.5em} \begin{tabular}{lc} \toprule Configuration & Relative QPS \\ \midrule GCR: na\"ive implementation & $1$ \\ \quad + KV cache (Section~\ref{sec:kvcache}) & $\sim\!2\times$ \\ \quad + Batched inference (Section~\ref{sec:batched}) & $\sim\!3.4\times$ \\ \quad + Multi-forward pagination (Section~\ref{sec:multiforward}) & $\sim\!5.4\times$ \\ \quad + Ahead-of-time compilation (Section~\ref{sec:aot}) & $\sim\!10\times$ \\ \bottomrule \end{tabular} \end{table}
}
{\sloppy
\subsection{Open-Source Dataset}
We evaluate GCR on KuaiRand~\citep{gao2022kuairand}, a publicly available
short-video recommendation dataset collected from Kuaishou. Its timestamped
impression logs and per-item engagement labels allow us to reconstruct ordered
slates and compare pointwise and slate-aware prediction. We use a per-user
chronological split, reserving each user's final eight slates for evaluation.
The held-out sets contain 36,881 candidate impressions for KuaiRand-1K and
1,017,496 for KuaiRand-27K. Preprocessing and splitting details are provided in
the \hyperref[app:kuairand]{Supplemental Materials}.
We compare GCR with a pointwise HSTU baseline and Seq2Slate. The HSTU--GCR
comparison isolates contextual conditioning: these models have matched
architectures, parameter counts, and FLOPs, and use identical training examples,
features, and optimization settings. They differ only in the candidate attention
mask. HSTU candidates attend to the user history and themselves, whereas GCR
candidates additionally attend causally to preceding items in the slate.
Seq2Slate uses an LSTM-based recurrent encoder-decoder with the same features,
eight-task prediction head, and masked binary cross-entropy objective. All
reported runs use seed 42, one epoch, and batch size 32; detailed architecture
and implementation settings are provided in the
\hyperref[app:kuairand]{Supplemental Materials}.
Table~\ref{tab:kuairand} reports AUC for five engagement tasks. On KuaiRand-1K,
GCR improves over HSTU on click, like, long-view, and profile-enter, with comment
as the only exception. On KuaiRand-27K, GCR improves click, like, and long-view,
while comment and profile-enter do not improve. Seq2Slate has lower AUC than both HSTU and GCR on all five tasks across both KuaiRand datasets. The
consistent HSTU--GCR gains on click, like, and long-view across both dataset
scales support the predictive value of causal slate context beyond the in-house
setting.
\begin{table}[h]
\centering
\caption{AUC on KuaiRand over held-out slates under the one-epoch setting (higher is better; bold is best per task within each dataset).}
\label{tab:kuairand}
\vspace{0.5em}
\small
\setlength{\tabcolsep}{4pt}
\begin{tabular}{@{}ll|ccccc@{}}
\toprule
\textbf{Dataset} & \textbf{Model} & \textbf{Click} & \textbf{Like} & \textbf{Long-view} & \textbf{Comment} & \textbf{Profile-enter} \\
\midrule
\multirow{3}{*}{KuaiRand-1K} & Seq2Slate & 0.6892 & 0.6151 & 0.6756 & 0.6511 & 0.6456 \\
 & HSTU & 0.7411 & 0.7780 & 0.7451 & \textbf{0.8133} & 0.7027 \\
 & GCR & \textbf{0.7424} & \textbf{0.7814} & \textbf{0.7461} & 0.8063 & \textbf{0.7041} \\
\midrule
\multirow{3}{*}{KuaiRand-27K} & Seq2Slate & 0.7429 & 0.8960 & 0.7520 & 0.7786 & 0.7118 \\
 & HSTU & 0.7517 & 0.9206 & 0.7603 & \textbf{0.8543} & \textbf{0.8345} \\
 & GCR & \textbf{0.7525} & \textbf{0.9213} & \textbf{0.7614} & 0.8528 & 0.8335 \\
\bottomrule
\end{tabular}
\end{table}
}
}
\section{Conclusion}
We presented Generative Contextual Ranking, which replaces independent user–item scoring with autoregressive, request-level slate construction. By conditioning each selection on the user history and the items already placed, and by executing the policy layer inside the decoding loop, GCR constructs the slate through prefix-conditioned engagement predictions and per-step policy execution rather than repairing a list after it has been ordered. Because it decodes over real candidate items rather than intermediate identifiers, GCR can be inserted at any ranking stage without a full-stack rewrite. A set of serving optimizations recovers approximately 10$\times$ in throughput, allowing GCR to replace the production ranker on the same hardware. Experiments on a large-scale short-form video platform and on a public benchmark show improved offline prediction quality and statistically significant online gains.
\section*{Acknowledgments}
The authors would like to thank Yueming Wang, Rui Jian, Eric Dong, Xialu Li,
Kallan Bao, Da Zhong, Fei Peng, Yingji Zhang, Ariel Ji, Qi Li, Chun-Wei Chen,
Hanzhao Wang, Lei Chen, Yue Zhou, Yanhong Wu, Liang Zhang, Jun Xu, Zhe Wang,
Chang Liu, Penny Pan, Baokui Yang, Romaine Knight, John Miller, Rex Cheung, and
Assaf Cohen for their valuable discussions and feedback throughout this work.
We are also grateful to Bi Xue, Shilin Ding, Bo Feng, Yanchen Wang, and
Zellux Wang for their support with the project.
\clearpage
\newpage
\bibliographystyle{assets/plainnat}
\bibliography{paper}
\clearpage
\newpage
\beginappendix
\section{Supplemental Materials: KuaiRand Reproducibility Details}
\label{app:kuairand}
\subsection{Dataset and slate reconstruction}
KuaiRand-1K contains 1,000 users, approximately 4.37 million videos, and 11.7 million standard-policy interactions across the two periods in Table~\ref{tab:kuairand-split}; KuaiRand-27K scales this to 27,285 users and 215.9 million interactions over the same two periods. KuaiRand exposes no explicit request ID or displayed position, but each logged event carries a \texttt{tab} feature indicating the serving surface. Slates are reconstructed as maximal same-timestamp runs in which every candidate has tab~1 (the single-column short-form video interface), with raw row order as the position proxy. Only tab~1 events are used, for both candidate slates and UIH timelines. Same-timestamp tab-1 runs are chained into non-overlapping slate examples per user in raw chronological order, with no truncation and no shuffling. Each example contains a user token, the adjacent preceding tab-1 UIH capped at 200 events, one ordered candidate slate, and candidate-level engagement outcomes. Each user's last 8 slate chains are held out for evaluation ($\sim$80/20 split), with earlier chains supplying training examples whose history-plus-target ranges do not overlap. Random-exposure logs are not used.
\begin{table}[h]
\centering
\caption{KuaiRand raw periods and processed slate counts. Periods are joined per user into one chronological event store; evaluation holds out each user's last 8 slates. Log names prepend \texttt{log\_standard\_} to the period and append \texttt{\_1k.csv} (one file) or \texttt{\_27k\_part1/2.csv} (two parts).}
\label{tab:kuairand-split}
\vspace{0.5em}
\begin{tabular}{@{}lrr@{}}
\toprule
\textbf{Artifact} & \textbf{1K} & \textbf{27K} \\
\midrule
Events \texttt{4\_08\_to\_4\_21} (earlier) & 5,055,984 & 90,261,063 \\
Events \texttt{4\_22\_to\_5\_08} (later) & 6,657,061 & 125,663,960 \\
\midrule
Training slates & 30,354 & 851,219 \\
Evaluation slates & 7,230 (19.2\%) & 199,655 (19.0\%) \\
Evaluation candidate labels & 36,881 & 1,017,496 \\
\bottomrule
\end{tabular}
\end{table}
The resulting slate counts are summarized in Table~\ref{tab:kuairand-split}. HSTU and GCR consume identical processed examples; the treatment changes only the attention behavior of the final four layers.
\subsection{Features and objective}
Each request starts with a learned user token combining user ID, user type, log1p-transformed numeric profile features, and embeddings for 26 categorical profile fields. UIH and candidate videos receive video-ID embeddings plus content metadata (hashed author and music IDs, video and upload type, visibility, music type, up to five mean-pooled tags, duration, dimensions, aspect ratio, presence indicators) and event context (relative time, minute of day, day of month, random-exposure indicator, tab); monthly aggregate video statistics are not used. UIH events include observed historical engagement; candidate outcomes (click, like, follow, long-view, comment, forward, hate, profile-enter, play-time, stay-time) are never model inputs. All three models produce eight logits per candidate through the same head (LayerNorm, 64-to-256 linear, SiLU, dropout 0.1, 256-to-8 output) and train with masked binary cross entropy; we report the five tasks with enough positives for comparison (follow, forward, and hate are omitted as too sparse on 1K). Positive rates on the evaluation candidates are 51.36\%, 2.48\%, 37.80\%, 0.40\%, 2.64\% for click, like, long-view, comment, profile-enter on 1K (36,881 candidates) and 50.77\%, 2.58\%, 37.18\%, 0.35\%, 2.60\% on 27K (1,017,496 candidates).
\subsection{Model architectures}
HSTU and GCR share the same depth configuration, denoted (4+4): four shared encoder blocks plus four upper blocks. UIH states update through all eight blocks in both. In HSTU (4+4), each candidate attends to the full valid UIH and itself, never another candidate. In GCR (4+4), the first four blocks are the same candidate-independent encoder; the final four are full-joint decoder layers in which candidate $j$ additionally attends to earlier candidate representations, never future ones. No prior candidate outcome is exposed.
The Seq2Slate baseline uses four LSTM encoder layers and one LSTM decoder layer
at width 64. The encoder processes the ordered user token, history and candidates
causally; the decoder consumes a learned start vector followed by preceding
candidate embeddings in logged order. The combined encoder/decoder
representations feed the same eight-task engagement head and are trained with
masked binary cross entropy.
\subsection{Training}
All reported runs use one epoch, batch size 32, no training shuffle, and seed 42
with deterministic settings and TF32 disabled. Dense parameters use AdamW
(lr 0.001, weight decay 0.0001). HSTU and GCR use embedding width 64 with one
attention head, attention dropout 0, and linear and head dropout 0.1.
For the Seq2Slate 27K baseline, video embeddings use an SSD virtual-table backend
with fused row-wise Adagrad updates. Its dense AdamW optimizer uses betas
$(0.9, 0.98)$.
\end{document}